\documentclass[10pt,conference,a4paper]{IEEEtran}
\IEEEoverridecommandlockouts
\usepackage{cite}
\usepackage[tbtags]{amsmath}
\usepackage{amssymb,amsfonts}
\usepackage{algorithmic}
\usepackage{graphicx}
\usepackage{textcomp}
\usepackage{xcolor}
\usepackage{caption}
\usepackage{commath}
\usepackage{gensymb}
\usepackage{subcaption}
\usepackage[top=1.9cm,bottom=2.54cm,left=1.6cm,right=1.6cm,footskip=1.27cm,headsep=0.33cm]{geometry}

\def\BibTeX{{\rm B\kern-.05em{\sc i\kern-.025em b}\kern-.08em
    T\kern-.1667em\lower.7ex\hbox{E}\kern-.125emX}}

\begin{document}

\setlength{\columnsep}{0.63cm}

\title{Correlated Rayleigh Fading Modeling for Near-Field Channels with Uniform Planar Arrays}

\author{Mahmoud Zaher, and Emil Björnson\\
Department of Communication Systems, KTH Royal Institute of Technology, Sweden\\
 \{mahmoudz, emilbjo\}@kth.se%

\thanks{This work was supported by the SUCCESS grant from the Swedish Foundation for Strategic Research and the Grant 2022-04222 from the Swedish Research Council.}}

\maketitle

\begin{abstract}

Conventional wireless networks have always operated in the far-field region of antenna arrays. The emergence of extremely large aperture arrays suggests that future communication will also occur in the radiative near-field, which may extend for hundreds of meters. Near-field mobile communications concurrently pose several challenges and opportunities for the design of wireless networks. Among these challenges is the lack of stochastic channel models that can accurately describe performance using statistics of the propagation environment. Such models are particularly needed for lower frequencies, where the common near-field assumption of a channel composed of a few propagation paths is unrealistic. This paper fills this gap and develops a novel near-field stochastic channel model. The model captures the main spatial channel characteristics by considering a local scattering correlation model in both the angular and distance domains and incorporating a 3GPP-compliant, spatially consistent correlated shadowing model. Numerical results show that our derived analytical model closely matches its numerical counterpart with $98.7\,\%$ reduction in the average runtime.
\end{abstract}

\section{Introduction}

Extremely large multiple-input multiple-output (XL-MIMO) is a promising candidate technology for sixth-generation (6G) mobile communication networks. Compared with conventional massive MIMO systems, transitioning to XL-MIMO introduces several new channel properties. In particular, when XL-MIMO is deployed at the base station (BS), user equipments (UEs) and scatterers are more likely to be located in the radiative near-field region rather than the far-field region of the BS array \cite{lu2022communicating}. The far-field refers to the propagation range at which the direction and channel gain are approximately the same from all elements in the array \cite{bjornson2020power}, which gives rise to the conventional uniform plane wave (UPW) approximation. In the near-field region, the UPW property, which is commonly adopted for simpler channel modeling and performance analysis, can become an inaccurate approximation.

In \cite{lu2022communicating,liu2023near}, an overview of channel models applicable at different communication distances is presented, including the UPW model representing far-field communication, the uniform spherical wave (USW) and the non-uniform spherical wave (NUSW) models, which describe near-field communication channels. The work in \cite{bjornson2021primer} has established that distance-dependent near-field beamfocusing can be utilized for communication distances smaller than $d_\mathrm{FA} / 10$, with $d_\mathrm{FA}$ marking the classical Fraunhofer array (or Rayleigh) distance, where strong near-field effects are observed. In \cite{kosasih2024finite}, a uniform planar array (UPA) with different antenna geometries is analyzed. Moreover, an analytical framework for the effective degrees of freedom of the near-field channel with various array geometries is provided in \cite{wang2025analytical}. Although providing rigorous mathematical formulations, all of the above works are limited to a line-of-sight (LoS) channel, which restricts their domain of applicability, particularly in lower frequency bands. Moving forward, \cite{chen2024non,xu2024joint} consider a near-field channel model composed of a few scattered paths for a uniform linear array (ULA) and a UPA, respectively, whereas a similar mixed LoS/NLoS model between two arbitrarily placed ULAs is presented in \cite{lu2023near}.

Different from some existing misconceptions that near-field effects only exist in high-frequency bands, the Fraunhofer array distance, which characterizes the border between near-field and far-field regions, may extend for hundreds of meters---even in the sub-$6\,$GHz band. In fact, if the array aperture length is not fixed and is defined as a multiple of the wavelength, the Fraunhofer array distance increases with decreasing frequency \cite{lu2024tutorial}. Notably, in the lower frequency band, the rich scattering environment necessitates the development of near-field correlation-based stochastic channel models, since the channel is not dominated by specular reflections. To this end, a closed-form expression for the near-field spatial correlation matrix considering the von Mises spatial scattering and generalized one-ring model was derived for an XL-MIMO ULA in \cite{dong2022near}. The paper \cite{tian2025mid} investigates the near-field spatial correlation of ULAs considering multiple scattering clusters at both the transmitter and receiver sides while considering the von Mises scattering in the angle domain and disregarding the scattering distribution in the distance domain, with a particular focus on the mid-band spectrum. Reference \cite{demir2024spatial} resorted to computing a semi-closed form expression for the spatial correlation matrix of a UPA relying on a simplified spatial scattering function that spans a certain desired domain input.

The main goal of this paper is to develop a near-field correlation-based stochastic channel model that captures the main propagation effects in practical near-field communication scenarios. Such a model is specifically well-suited for lower frequency bands that are distinguished by their rich scattering environments. The model accounts for the array geometry of an arbitrarily shaped rectangular UPA. Our aim is to provide a straightforward yet realistic near-field channel model with closed-form expressions that can be efficiently utilized and widely adopted for large system-level performance evaluation.

\section{System Model}\label{model}

\begin{figure}
\centering
\setlength{\abovecaptionskip}{0.3cm plus 0pt minus 0pt}
\includegraphics[scale=0.58]{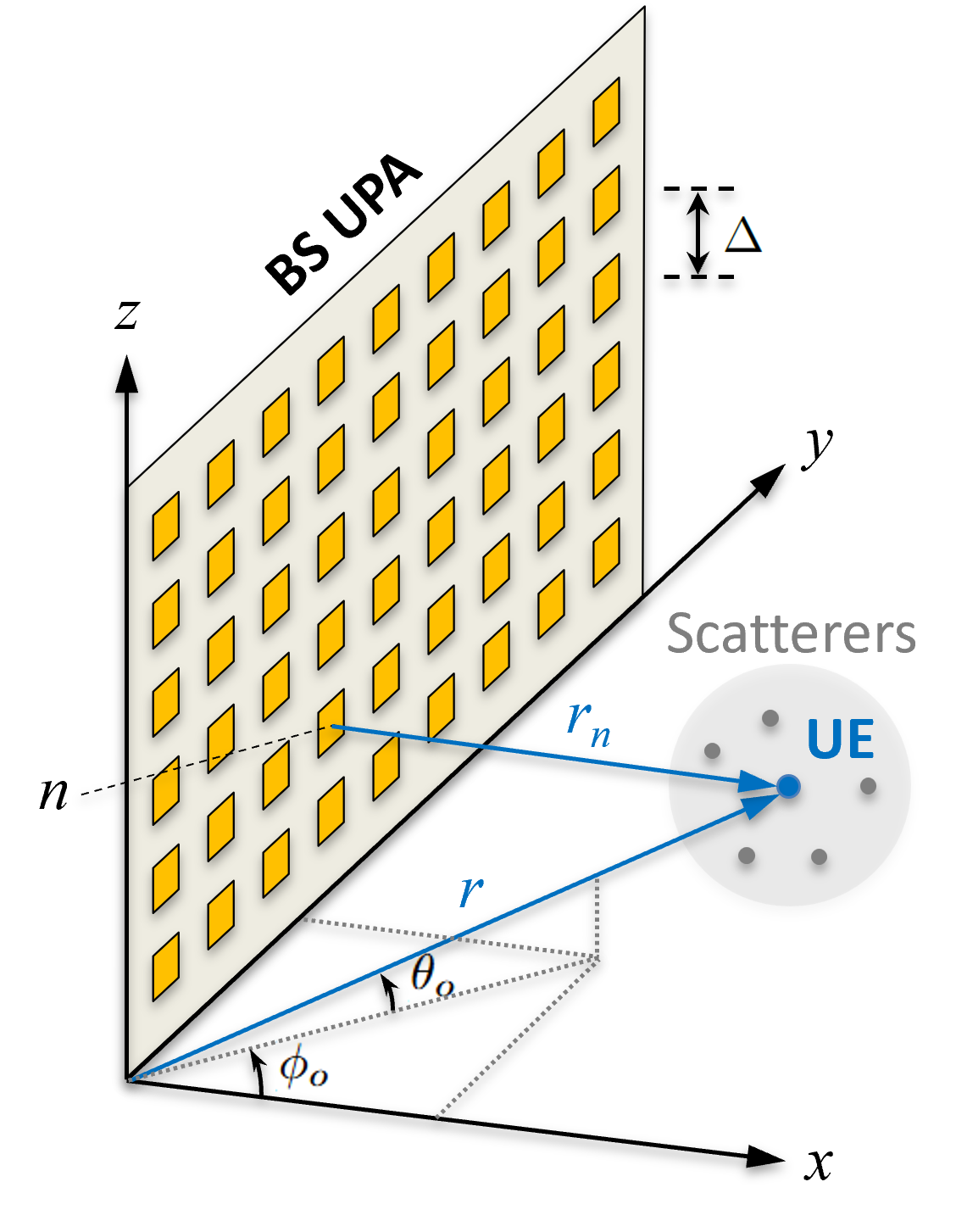}
\caption{Scenario geometry with the BS UPA on the yz-plane and a UE at an arbitrary position.}
\label{system_model}
\vspace{-1em}
\end{figure}

We consider an XL-MIMO BS equipped with an extremely large UPA composed of $N$ isotropic antennas. The UPA has $N_H$ antennas in the horizontal direction and $N_V$ antennas in the vertical direction such that $N = N_HN_V$. We consider uniform spacing between adjacent array elements in the horizontal and vertical directions of $\Delta$. The position of the first element is taken as the origin and the elements are ordered row-wise such that $i_n = \mathrm{mod}(n - 1, N_H)$ is the horizontal index, $j_n = \lfloor(n - 1)/N_H\rfloor$ is the vertical index, where $\mathrm{mod}(\cdot)$ is the modulus operator and $\lfloor\cdot\rfloor$ is the floor operator. Without loss of generality, we assume that the array is deployed in the yz-plane such that the location of the $n^{th}$ antenna is given by $\mathbf{u}_n = [0, i_n\Delta, j_n\Delta]^T$. The system model is depicted in Fig.~\ref{system_model}.

\subsection{Near-Field Array Response}

To distinguish between the radiative near-field and the far-field approximation, the Fraunhofer array distance $d_\mathrm{FA} = 2D^2/\lambda$ is utilized, where $D = \sqrt{N_H^2 + N_V^2}\Delta$ represents the aperture length and $\lambda$ is the wavelength. Following the definition of the uniform power distance $d_\mathrm{UP} = 2D$ in \cite{bjornson2020power}, we consider that a single-antenna UE is located at distance $r$ from the origin, which lies in the radiative near-field in the uniform power region, i.e., $d_\mathrm{UP} \leq r \leq d_\mathrm{FA}$, such that the UE experiences a USW. This so-called USW model can adequately address most practical near-field communication scenarios, as the uniform power distance is, in general, very close to the BS \cite{liu2023near}. 
The array response vector, which characterizes the USW model for the distance $r$ and angles $\phi, \theta$, is given by 
\begin{equation}
    \mathbf{a}\left(r, \phi, \theta\right) = \left[e^{-j\frac{2\pi}{\lambda}(r_1-r)}, \hdots, e^{-j\frac{2\pi}{\lambda}(r_N-r)}\right]^T.
    \label{array_response}
\end{equation}
Note that the spherical wavefront is not only characterized by the azimuth and elevation angles representing the direction of the wave as in the far-field, but also by the distance between the BS and the UE. In \eqref{array_response}, $r_n$ denotes the distance between the UE and element $n$ of the UPA, and is given by
\begin{equation}
\begin{split}
    r_n &= \Bigl(\left(r\cos(\theta)\cos(\phi) - 0\right)^2 + \left(r\cos(\theta)\sin(\phi) - i_n\Delta\right)^2\\
    &\hspace{1em}+ \left(r\sin(\theta) - j_n\Delta\right)^2\Bigr)^{\frac{1}{2}}\\
    &\hspace{-6pt}= r\biggl(\hspace{-1pt}1 - 2\Delta\frac{i_n\cos(\theta)\sin(\phi) + j_n\sin(\theta)}{r} + \Delta^2\frac{i_n^2 + j_n^2}{r^2}\biggr)^{\hspace{-2pt}\frac{1}{2}}\\
    &\hspace{-6pt}\approx r - \Delta\left(i_n\cos(\theta)\sin(\phi) + j_n\sin(\theta)\right) + \Delta^2\frac{i_n^2 + j_n^2}{2r},
\end{split}
\end{equation}
where the last line represents the first-order Taylor approximation ($\sqrt{1 + x} \approx 1 + \frac{1}{2}x$,  for small $x$), which is commonly called the Fresnel approximation. The Fresnel distance, which determines the region where this approximation does not introduce significant phase errors is $d_\mathrm{Fr} = 0.5(D^4/\lambda)^{1/3}$ \cite{stutzman2012antenna,selvan2017fraunhofer}. The $n^{th}$ entry of the array response vector becomes
\begin{equation}
    \mathrm{exp}\biggl(\hspace{-1pt}{j\frac{2\pi}{\lambda}\Bigl[\Delta\hspace{-1pt}\left(i_n\cos(\theta)\sin(\phi) + j_n\sin(\theta)\right) - \Delta^{\hspace{-0.5pt}2}\frac{i_n^2 + j_n^2}{2r}\Bigr]}\biggr)
\end{equation}
The USW model, after applying the Fresnel approximation, is sometimes referred to as the parabolic wave model \cite{lu2024tutorial}.

\section{Characterization of XL-MIMO Channels}

Although physical channel models provide high accuracy, they are very complex, making them less suitable for theoretical performance analysis when the number of antennas is large. In contrast, analytical channel models, including correlation-based channel models, offer simpler yet essential structural representations, which make them more practical for transmission strategy design and capacity analysis \cite{tian2025mid}. We consider a narrow-band channel in which each realization is frequency-flat and quasi-static in time, but our model can be applied to each subcarrier in a multicarrier system.

\subsection{Spatial Scattering And Channel Correlation}

In a rich scattering environment, the central limit theorem entails that as the number of scattered paths reaching the UE grows large, the distribution of the channel between the BS and the UE approaches a Gaussian distribution. Incorporating the array geometry and the spatial scattering function $f(r, \phi, \theta)$ that determines the shape of the scattering environment, the channel between the BS and a given UE can be written as
\begin{equation}
    \mathbf{h} \sim \mathcal{N}_{\mathbb{C}}\left(\mathbf{0}, \mathbf{R}\right),
\end{equation}
where the spatial correlation matrix fully describes the channel and is given by
\begin{equation}
    \mathbf{R} = \mathbf{D}_\beta^{\frac{1}{2}} \mathbf{R}_\mathrm{ss} \mathbf{D}_\beta^{\frac{1}{2}},
\end{equation}
\begin{equation}
    \mathbf{R}_\mathrm{ss} = \int\limits_{-\infty}^{\infty}\int\limits_{-\infty}^{\infty}\int\limits_{d_1}^{d_2} f\left(r, \phi, \theta\right)\mathbf{a}\left(r, \phi, \theta\right)\mathbf{a}^H\left(r, \phi, \theta\right)drd\phi d\theta,
\end{equation}
where $\mathbf{D}_\beta \in \mathbb{R}^{N \times N}$ is a diagonal matrix containing the large-scale fading and $\mathbf{R}_\mathrm{ss}$ is the normalized spatial correlation matrix due to small-scale fading. Note that the spatial scattering is defined not only based on the power angular spectrum as in the case of the far-field, but also based on the distance of the scatterers to the BS array.

We next consider specific scattering distributions to derive closed-form expressions for the spatial correlation matrix. More precisely, Gaussian angular spread $\phi_s \sim \mathcal{N}(0, \sigma_\phi^2)$ and $\theta_s \sim \mathcal{N}(0, \sigma_\theta^2)$ for the scattering in the azimuth and elevation domains is considered around the nominal angles $\phi_o$ and $\theta_o$, respectively; that is, $\phi = \phi_o + \phi_s$ and $\theta = \theta_o + \theta_s$. The nominal angles are calculated owing to the location of each UE with respect to the origin, whereas the angular standard deviations are selected based on a local scattering cluster around the UE. Moreover, we consider an independent inverse power-law scattering in the distance domain, which captures that the contribution of the different scatterers decreases with distance due to pathloss. As a result, the probability density function (PDF) of the multipath components in the distance domain is
\begin{equation}
    p(r) = \frac{\alpha - 1}{d_1^{1 - \alpha} - d_2^{1 - \alpha}}r^{-\alpha},  \quad d_1 \leq r \leq d_2, \quad \alpha \geq 2,
\end{equation}
where $d_1$ and $d_2$ correspond to the considered range where the contributions of the scatterers around the UE are assumed to be non-negligible and $\alpha$ is the pathloss exponent in the considered environment.

Let $d_H^{nm} = \frac{2\pi}{\lambda}\Delta(i_n - i_m)$, $d_V^{nm} = \frac{2\pi}{\lambda}\Delta(j_n - j_m)$ and $d_N^{nm} = \frac{\pi}{\lambda}\Delta^2(i_n^2 + j_n^2 - i_m^2 - j_m^2)$. The element in the $n^{th}$ row and $m^{th}$ column of $\mathbf{R}_\mathrm{ss}$ can be written as
\begin{equation}
\begin{split}
    \hspace{-0.1em}[\mathbf{R}_\mathrm{ss}]_{nm} &= \frac{\alpha - 1}{d_1^{1 - \alpha} - d_2^{1 - \alpha}}\underbrace{\int\limits_{d_1}^{d_2}r^{-\alpha}e^{-j\frac{d_N^{nm}}{r}}dr}_{I_1} \\
    &\hspace{-2.4em}\times\hspace{-2pt}\underbrace{\int\limits_{-\infty}^{\infty}\int\limits_{-\infty}^{\infty}\hspace{-2pt}p(\phi_s)p(\theta_s)e^{jd_H^{nm}\cos(\theta)\sin(\phi)}e^{jd_V^{nm}\sin(\theta)}d\phi_s d\theta_s}_{I_2},
    \label{R_nm}
\end{split}
\end{equation}
where $p(\phi_s)$ and $p(\theta_s)$ denote the PDFs of the scattering angular spread in the azimuth and elevation domains, respectively. The closed-form solution to the integral $I_1$ is given by
\begin{equation}
    I_1 = 
    \begin{cases}
    \textrm{For non-integer }\alpha\textrm{:} \\ \hspace{0.9em}\frac{\gamma(\alpha - 1, jd_N^{nm}/d_1) - \gamma(\alpha - 1, jd_N^{nm}/d_2)}{(jd_N^{nm})^{\alpha - 1}}, \\
    \textrm{For integer }\alpha\textrm{:} \\ \hspace{0.9em}\sum\limits_{q = 0}^{\alpha - 2}\frac{\left(\alpha - 2\right)!}{\left(jd_N^{nm}\right)^{\alpha - 1 - q}q!}\left(d_2^{-q}e^{-j\frac{d_N^{nm}}{d_2}} - d_1^{-q}e^{-j\frac{d_N^{nm}}{d_1}}\right)\hspace{-1pt}.
    \end{cases}
    \label{I1}%
\end{equation}
The detailed derivation is given in Appendix A. Moreover, by utilizing the following definitions
\begin{align}
    &W_{nm} = d_H^{nm}\cos(\theta_o)\sin(\phi_o) + d_V^{nm}\sin(\theta_o),\\
    &X_{nm} = d_H^{nm}\cos(\theta_o)\cos(\phi_o),\\
    &Y_{nm} = -d_H^{nm}\sin(\theta_o)\cos(\phi_o),\\
    &Z_{nm} = - d_H^{nm}\sin(\theta_o)\sin(\phi_o) + d_V^{nm}\cos(\theta_o),\\
    &\mu_{nm} = -Y_{nm}Z_{nm}\sigma_\theta^2\sigma_{nm}^2,\\
    &\sigma_{nm}^2 = \frac{\sigma_\phi^2}{Y_{nm}^2\sigma_\theta^2\sigma_\phi^2 + 1},
\end{align}
and assuming a small angular spread in the azimuth and elevation domains, an approximate closed-form solution to the integral $I_2$ is
\begin{equation}
    I_2 \approx \frac{e^{j(W_{nm} + X_{nm}\mu_{nm})}e^{\frac{\mu_{nm}^2}{2\sigma_{nm}^2}}e^{-\frac{Z_{nm}^2\sigma_\theta^2 + X_{nm}^2\sigma_{nm}^2}{2}}}{\sqrt{Y_{nm}^2\sigma_\theta^2\sigma_\phi^2 + 1}}.
    \label{I2}%
\end{equation}
The derivation is given in Appendix B.

\subsection{Spatial Non-Stationarity}

The term spatial non-stationarity has been used in different contexts. These include describing the non-stationarity arising from the second-order term $d_N^{nm}$ that appears in the near-field region, which makes the correlation coefficients rely not only on the inter-element distance, but also on the exact locations of the elements. It has also been utilized to describe different visibility regions for different parts of the XL-MIMO array, which can affect pathloss, shadowing, and the existence of a LoS component. In this section, we focus on the latter and develop a sub-array-based empirical pathloss and correlated shadowing model to account for the possible differences in large-scale fading across different parts of the XL-MIMO array. Recent measurement campaigns \cite{yuan2023spatial} have shown that the large-scale fading for an XL-MIMO array can be well-approximated by such a sub-array-based model, since the variation in large-scale fading across a relatively small sub-array is negligible \cite{chen2024non,xu2024joint}. Such model strikes a good balance between accuracy and complexity, by computing similar large-scale fading coefficients of nearby array elements within a sub-array only once. Moreover, \cite{yuan2023spatial} shows that the NUSW model is more suitable to describe power variations in the LoS scenario; however, it fails to capture the large variations in power across different antenna elements in the NLoS scenario, which is due to different visibility regions (or blockage) for different parts of the array. This suggests that using a correlated shadowing model is a better approach to describe these large-scale variations.

Inspired by the shadowing model in the 3GPP standard \cite{3gpp38901}, we develop a correlated shadowing model where the shadow fading coefficients $F_{sj} \sim \mathcal{N}(0, \sigma_\mathrm{sf}^2)$ for different sub-arrays and UEs are correlated as
\begin{equation}
    \mathbb{E}\left\{F_{sj}F_{tk}\right\} = \sigma_\mathrm{sf}^2e^{-d_{st}/d_\mathrm{sub}}e^{-d_{jk}/d_\mathrm{UE}},
\end{equation}
with $d_{st}$ marking the distance between the center points of sub-arrays $s$ and $t$, $d_{jk}$ denotes the distance between UEs $j$ and $k$, and $d_\mathrm{sub}$ and $d_\mathrm{UE}$ are the shadow fading decorrelation distances for the sub-arrays and UEs, respectively. These tunable decorrelation distances can be adjusted to cope with the specific propagation characteristics.
Utilizing the 3GPP \cite{3gpp38901} urban macro (UMa) pathloss model for each sub-array, the large-scale fading between sub-array $s$ and UE $j$ reads
\begin{equation}
\beta_{sj} = -13.54 - 20 \textrm{log}_{10}\left(f_c\right) - 39.08 \textrm{log}_{10}\left(\frac{d_{sj}}{1\,\textrm{m}}\right) + F_{sj} \hspace{2pt}\textrm{dB},
\label{pathloss}
\end{equation}
where $f_c$ is the carrier frequency in GHz and $d_{sj}$ marks the distance from the center of sub-array $s$ to UE $j$.

\section{Numerical Evaluation}

In this section, we corroborate the derived analytical results by numerical simulations. Specifically, we evaluate the resulting spatial correlation matrices of the derived closed-form expressions and compare them against their exact counterparts, obtained using numerical integration. The evaluation focuses on the structure of the correlation matrices in terms of the dominant eigenvalues and eigenvectors. We consider a half-wavelength spaced rectangular UPA of $N_H = 128$ and $N_V = 32$ antennas, such that $N = 4096$ antennas. The UPA is placed at a height of $h_\mathrm{BS} = 25\,\textrm{m}$, the standard deviation of the shadow fading is $\sigma_\mathrm{sf} = 6\,$dB, and the sub-array and UE decorrelation distances are both set to $d_\mathrm{sub} = d_\mathrm{UE} = 50\,\textrm{m}$. We assume $\phi_o \in \{0\degree, 45\degree\}$, the UE height $h_\mathrm{UE} = 1.5\,\textrm{m}$, and that $\theta_o$ is calculated based on the scenario geometry. The standard deviations of the angular spread in the azimuth and elevation domains are set to $\sigma_\phi = 10\degree$ and $\sigma_\theta = 5\degree$, respectively.\footnote{The root mean square error (RMSE) for the sine and cosine small angle approximations utilized to obtain the closed-form expression in \eqref{I2} are $\epsilon_{\sin}^{\mathrm{rms}} = 0.645\sigma^3 + O(\sigma^5)$ and $\epsilon_{\cos}^{\mathrm{rms}} = 0.866\sigma^2 + O(\sigma^4)$, respectively. With the above standard deviations in the angular spread, this results in $\epsilon_{\sin}^{\mathrm{rms}} \approx 3.4\times 10^{-3}~(2.0\,\%)$ and $\epsilon_{\cos}^{\mathrm{rms}} \approx 0.0264~(2.7\,\%)$ in the azimuth domain, and $\epsilon_{\sin}^{\mathrm{rms}} \approx 4.3\times 10^{-3}~(0.5\,\%)$ and $\epsilon_{\cos}^{\mathrm{rms}} \approx 6.6\times 10^{-3}~(0.66\,\%)$ in the elevation domain.} We consider a carrier frequency of $f_c = 3\,$GHz. Moreover, the non-negligible scattering components in the distance domain are assumed to occupy $d_2 - d_1 = 100\,\textrm{m}$ around the UE with $d_1 \geq 10\,$m and $\alpha = 3$. The main simulation parameters are summarized in Table \ref{param}.

To compute the non-stationary large-scale fading coefficients, the array is divided into $L = 16$ square sub-arrays of $16 \times 16$ elements. This results in a Fraunhofer array distance of $d_\mathrm{FA}^{\mathrm{sub}} = 25.6\,\textrm{m}$ for each sub-array, which is roughly the considered BS height, ensuring that all plausible UEs are in the far-field of each sub-array. On the other hand, for the entire UPA, the Fraunhofer array distance is $d_\mathrm{FA} = 870.4\,\textrm{m}$ and the uniform power distance is $d_\mathrm{UP} = 13.2\,\textrm{m}$. The adopted common near-field distances, which define the different near-field propagation regions and characteristics described earlier, are summarized in Table \ref{imp_distances}.

\begin{table}
\begin{center}
\caption{Simulation parameters.}
\begin{tabular}{ |c|c| }
\hline
Number of BS antennas & $N = 4096$ \\
Number of sub-arrays $(16 \times 16 \textrm{ elements})$ & $L = 16$ \\
Standard deviation of shadow fading & $\sigma_\mathrm{sf} = 6\,$dB \\
Decorrelation distance of shadow fading & $d_\mathrm{sub} = d_\mathrm{UE} = 50\,\textrm{m}$ \\
Azimuth angular spread & $\sigma_\phi = 10\degree$ \\
Elevation angular spread & $\sigma_\theta = 5\degree$ \\
BS height & $h_\mathrm{BS} = 25\,\textrm{m}$ \\
UE height & $h_\mathrm{UE} = 1.5\,\textrm{m}$ \\
Carrier frequency & $f_c = 3\,$GHz \\
\hline
\end{tabular}
\label{param}
\end{center}
\end{table}
\begin{table}
\begin{center}
\caption{Near-field distance markers.}
\begin{tabular}{ |c|c|c| }
\hline
\textbf{Parameter} & \textbf{Full BS array} & \textbf{Sub-array} \\
\hline
Aperture length & $D = 6.6\,\textrm{m}$ & $D^\mathrm{sub} = 1.13\,\textrm{m}$ \\
Uniform power distance & $d_\mathrm{UP} = 13.2\,\textrm{m}$ & $d_\mathrm{UP}^\mathrm{sub} = 2.26\,\textrm{m}$ \\
Fraunhofer array distance & $d_\mathrm{FA} = 870.4\,\textrm{m}$ & $d_\mathrm{FA}^{\mathrm{sub}} = 25.6\,\textrm{m}$ \\
\hline
\end{tabular}
\label{imp_distances}
\end{center}
\vspace{-1em}
\end{table}

\begin{figure}
\setlength{\abovecaptionskip}{0.3cm plus 0pt minus 0pt}
\begin{subfigure}{.5\textwidth}
\centering
\includegraphics[scale=0.465]{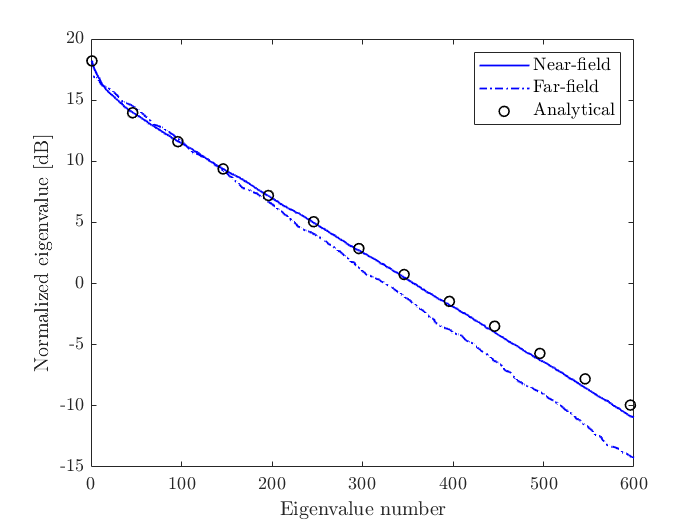}
\caption{$\phi_o = 0\degree$.}
\label{eigenvalues1}
\end{subfigure}
\begin{subfigure}{.5\textwidth}
\centering
\includegraphics[scale=0.465]{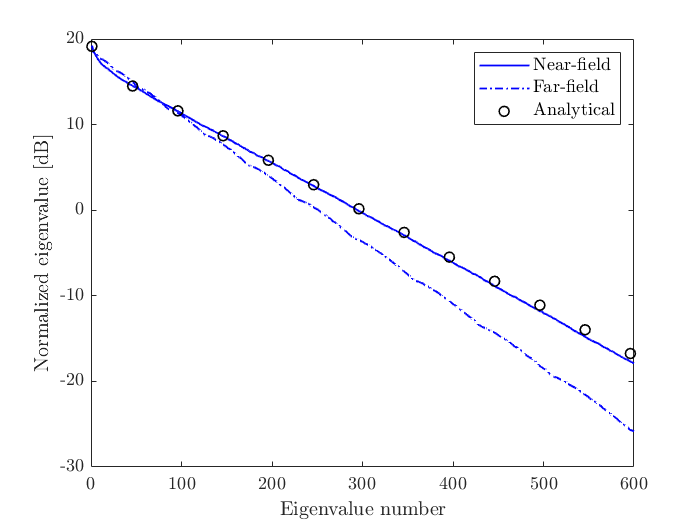}
\caption{$\phi_o = 45\degree$.}
\label{eigenvalues2}
\end{subfigure}
\caption{Sorted eigenvalues of the spatial correlation matrix for near-field and far-field channel models.}
\label{eigenvalues}
\vspace{-1em}
\end{figure}

Figs.~\ref{eigenvalues1} and \ref{eigenvalues2} plot the sorted eigenvalues of the analytical and numerical solutions of the spatial correlation matrix $\mathbf{R}$ for a UE placed at distance $r = 40\,\textrm{m}$ from the origin (the lower left corner of the BS UPA) with a nominal azimuth angle of $\phi_o = 0\degree$ and $\phi_o = 45\degree$, representing broadside and non-broadside channels, respectively. The UPW far-field approximation is also shown for comparison. The figures verify the accuracy of the derived low-complexity closed-form solution when compared to the exact numerical evaluation for both scenarios in terms of the strength of the dominant eigenvalues. In addition, both scenarios exhibit a noticeable rightward shift in the near-field curves, highlighting a significant energy spread effect of near-field propagation paths in the angular domain, as compared to far-field propagation, and showing the mismatch between the two propagation models. Consequently, the effective rank of the spatial correlation matrix is higher in the near-field, which is seen to be more pronounced in the non-broadside case. This shows that near-field propagation offers higher spatial diversity and degrees of freedom in the considered NLoS scenario as compared to far-field propagation.

To fully evaluate the accuracy of the closed-form expressions, we compute the chordal distance between the dominant eigenspaces of the derived analytical spatial correlation matrix and the one computed by numerical integration of \eqref{R_nm}.
The chordal distance between the unitary matrices $\mathbf{U}_1$, $\mathbf{U}_2 \in \mathbb{C}^{N \times p}$, containing the $p$-dominant eigenvectors as columns, is a measure of how different the spanned dominant eigenspaces of the spatial correlation matrices. The chordal distance is defined as
\begin{equation}
    d_\mathrm{C}\left(\mathbf{U}_1,\mathbf{U}_2\right) = \norm{\mathbf{U}_1\mathbf{U}_1^H - \mathbf{U}_2\mathbf{U}_2^H}_F^2.
\end{equation}
In the case of unitary matrices, the chordal distance can have a value of $0 \leq d_\mathrm{C} \leq 2p$. If $\mathbf{U}_1 = \mathbf{U}_2$, then $d_\mathrm{C}\left(\mathbf{U}_1,\mathbf{U}_2\right) = 0$. Instead, if $\mathbf{U}_1^H\mathbf{U}_2 = 0$, then $d_\mathrm{C}\left(\mathbf{U}_1,\mathbf{U}_2\right) = 2p$; meaning that the smaller the chordal distance, the more similar the spanned dominant eigenspaces of the correlation matrices. In our specific scenario, we utilized the value of $p$ dominant eigenvectors, which cover $99\,\%$ of the available power.

\begin{figure}
\centering
\setlength{\abovecaptionskip}{0.3cm plus 0pt minus 0pt}
\includegraphics[scale=0.46]{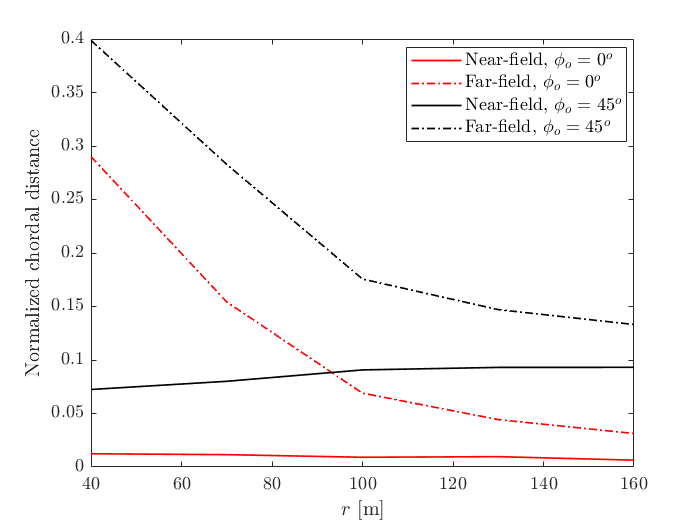}
\caption{Normalized chordal distance to the dominant eigenspace of the numerical spatial correlation matrix.}
\label{chordal}
\vspace{-0.5em}
\end{figure}

Fig.~\ref{chordal} plots the chordal distance, normalized by its maximum value, between the dominant eigenspace of the exact numerical evaluation of the spatial correlation matrix and the near-field closed-form expressions. The chordal distance to the far-field approximation is shown for comparison. The result shows that the derived analytical solution closely matches the numerical evaluation for the broadside ($\phi_o = 0\degree$) case. For the non-broadside ($\phi_o = 45\degree$) case, a greater deviation in the dominant eigenspace is seen, however, still providing more than $90\,\%$ similarity to the numerical evaluation.
Moreover, especially for distances below $d_\mathrm{FA}/10$, and due to the apparent phase variations of the near-field propagation in this region, it can be seen that the far-field approximation fails to provide a reasonable approximation of the eigenspace of its near-field counterpart, which necessitates the utilization of the proposed near-field channel model, particularly in this region. This conforms with the results in \cite{bjornson2021primer} that determine the region where strong near-field effects are observed for a LoS scenario. It is worth mentioning that, particularly in the non-broadside channel case, the model accuracy decreases when the standard deviations of angular spread increase. This is expected as the utilized first-order approximation starts to deviate from its true value, with the leading-order phase error term being dependent on the nominal azimuth and elevation angles.

We highlight that the derived analytical expressions provide $98.7\,\%$ reduction in the average runtime compared to their numerical counterpart, enabling the computation of the simulated large spatial correlation matrix $\mathbf{R} \in \mathbb{C}^{4096 \times 4096}$ in merely $46$ seconds, instead of $63$ minutes. Such efficiency is crucial for performance evaluation and algorithm design in XL-MIMO systems. We use the same platform for performing all simulations for a fair comparison: a 4 core Intel(R) Core i5-10310U CPU with 1.7 GHz base frequency and 4.4 GHz turbo frequency. All programs are written in Matlab.

\section{Conclusions}

In this paper, we have focused on near-field channel modeling, which is vital for accurate design and evaluation of next-generation XL-MIMO systems. We derive an analytical near-field channel model with closed-form expressions and show the accuracy of the analysis numerically.
Specifically, the model captures simplified yet fundamental structural characteristics while achieving runtimes that are orders-of-magnitude lower than its exact numerical counterpart, making it well suited for transmission strategy design and capacity analysis. As a result, it can be efficiently utilized and broadly adopted for large-scale system-level performance evaluation.
We showcase the need for near-field channel modeling for a NLoS Rayleigh fading environment, where the far-field assumption fails to capture the main propagation characteristics for a relatively large propagation region. The analysis shows that deploying XL-MIMO arrays will transform a significant portion of future mobile communications to the near-field region rather than the far-field region of the BS array, even for the sub-$6\,$GHz band. The extended article of this paper includes fine-tuning of the model parameters based on channel measurements, multiple scattering clusters, and extracting insights about channel capacity and degrees of freedom compared to far-field channels.

\section*{Appendix A\\Solution to $I_1$}

First, we utilize the substitution $x = jd_N^{nm}/r \Rightarrow dr = -(jd_N^{nm}/x^2)dx$ to reformulate the integral in the standard form of the gamma function. The integral $I_1$ can then be rewritten with limits $x_1 = jd_N^{nm}/d_1$ and $x_2 = jd_N^{nm}/d_2$ as
\begin{equation}
\begin{split}
    I_1 &= -\int\limits_{x_1}^{x_2}\left(\frac{x}{jd_N^{nm}}\right)^{\alpha}e^{-x}\left(\frac{jd_N^{nm}}{x^2}\right)dx \\
    &= -\frac{1}{\left(jd_N^{nm}\right)^{\alpha - 1}}\int\limits_{x_1}^{x_2}x^{\alpha - 2}e^{-x}dx.
\end{split}
\end{equation}
For non-integer values of $\alpha$, the integral can only be evaluated in closed-form in terms of the lower incomplete gamma function $\gamma(\cdot, \cdot)$ as
\begin{equation}
    I_1 = \frac{\gamma(\alpha - 1, x_1) - \gamma(\alpha - 1, x_2)}{(jd_N^{nm})^{\alpha - 1}}.
\end{equation}
Note that the incomplete gamma function can be quickly and easily computed by standard math packages.
For integer values of $\alpha$, the integral can be solved using integration by parts in $\alpha - 1$ steps, resulting in the following closed-form expression:
\begin{equation}
\begin{split}
    I_1 &= \sum_{i = 0}^{\alpha - 2}\frac{\left(\alpha - 2\right)!}{\left(jd_N^{nm}\right)^{\alpha - 1}\left(\alpha - 2 - i\right)!}x^{\alpha - 2 - i}e^{-x}\biggr|_{x_1}^{x_2} \\
    &= \sum_{q = 0}^{\alpha - 2}\frac{\left(\alpha - 2\right)!}{\left(jd_N^{nm}\right)^{\alpha - 1 - q}q!}r^{-q}e^{-jd_N^{nm}/r}\biggr|_{d_1}^{d_2},
\end{split}
\end{equation}
where the second line substitutes $x = jd_N^{nm}/r$ and performs a change in the summation index with $q = \alpha - 2 - i$.


\section*{Appendix B\\Solution to $I_2$}

Assuming small angular standard deviations, $\sigma_\phi$, $\sigma_\theta \ll 1$ radians, around the nominal azimuth and elevation angles, respectively, we utilize the following first-order Taylor approximations: $\cos(\phi_s) \approx 1$, $\cos(\theta_s) \approx 1$, $\sin(\phi_s) \approx \phi_s$, and $\sin(\theta_s) \approx \theta_s$. As a result, the exponential terms associated with the array response vector in the double integral over the angular deviations $I_2$ are approximated by
\begin{align}
    &e^{jd_H^{nm}\cos(\theta_o + \theta_s)\sin(\phi_o + \phi_s)}e^{jd_V^{nm}\sin(\theta_o + \theta_s)} \notag\\
    &\approx \underbrace{e^{j\left(d_H^{nm}\cos(\theta_o)\sin(\phi_o) + d_V^{nm}\sin(\theta_o)\right)}}_{e^{jW_{nm}}}\underbrace{e^{jd_H^{nm}\cos(\theta_o)\cos(\phi_o)\phi_s}}_{e^{jX_{nm}\phi_s}} \notag\\
    &\hspace{2.5pt}\times \underbrace{e^{j\left(-d_H^{nm}\sin(\theta_o)\cos(\phi_o)\phi_s - d_H^{nm}\sin(\theta_o)\sin(\phi_o) + d_V^{nm}\cos(\theta_o)\right)\theta_s}}_{e^{j(Y_{nm}\phi_s + Z_{nm})\theta_s}} \notag\\
    &= e^{jW_{nm}}e^{jX_{nm}\phi_s}e^{j(Y_{nm}\phi_s + Z_{nm})\theta_s}.
\end{align}
Consequently, $I_2$ can be approximated by
\begin{align}
    I_2 &\approx e^{jW_{nm}} \notag\\
    & \hspace{0.8em}\times \hspace{-3pt}\int\limits_{-\infty}^{\infty}\int\limits_{-\infty}^{\infty}\hspace{-2pt}p(\phi_s)p(\theta_s)e^{jX_{nm}\phi_s}e^{j(Y_{nm}\phi_s + Z_{nm})\theta_s}d\phi_s d\theta_s \notag\\
    &\hspace{-4pt}= e^{jW_{nm}}\hspace{-6pt}\int\limits_{-\infty}^{\infty}\hspace{-3pt}p(\phi_s)e^{jX_{nm}\phi_s}\hspace{-4pt}\int\limits_{-\infty}^{\infty}\hspace{-3pt}p(\theta_s)e^{j(Y_{nm}\phi_s + Z_{nm})\theta_s} d\theta_sd\phi_s \notag\\
    &\hspace{-4pt}= e^{jW_{nm}}\hspace{-6pt}\int\limits_{-\infty}^{\infty}\hspace{-3pt}p(\phi_s)e^{jX_{nm}\phi_s}\mathbb{E}_{\theta_s}\hspace{-2pt}\left\{e^{j(Y_{nm}\phi_s + Z_{nm})\theta_s}|\phi_s\right\}d\phi_s \notag\\
    &\hspace{-4pt}= e^{jW_{nm}}\hspace{-6pt}\int\limits_{-\infty}^{\infty}\hspace{-2pt}\frac{1}{\sqrt{2\pi}\sigma_\phi}e^{-\frac{\phi_s^2}{2\sigma_\phi^2}}e^{jX_{nm}\phi_s}e^{-\frac{(Y_{nm}\phi_s + Z_{nm})^2\sigma_\theta^2}{2}}d\phi_s \notag\\
    &\hspace{-4pt}= \frac{\sigma_{nm}}{\sigma_\phi}e^{jW_{nm}}e^{\frac{\mu_{nm}^2}{2\sigma_{nm}^2}}e^{-\frac{Z_{nm}^2\sigma_\theta^2}{2}} \notag\\
    &\hspace{0.8em}\times \hspace{-2pt}\int\limits_{-\infty}^{\infty}\hspace{-2pt}\frac{1}{\sqrt{2\pi}\sigma_{nm}}e^{-\frac{(\phi_s - \mu_{nm})^2}{2\sigma_{nm}^2}}e^{jX_{nm}\phi_s}d\phi_s \notag\\
    &\hspace{-4pt}= \frac{e^{j(W_{nm} + X_{nm}\mu_{nm})}e^{\frac{\mu_{nm}^2}{2\sigma_{nm}^2}}e^{-\frac{Z_{nm}^2\sigma_\theta^2 + X_{nm}^2\sigma_{nm}^2}{2}}}{\sqrt{Y_{nm}^2\sigma_\theta^2\sigma_\phi^2 + 1}}.
\end{align}


\vspace{5em}\section*{References}
\renewcommand{\refname}{ \vspace{-\baselineskip}\vspace{-1.1mm} }
\bibliographystyle{ieeetr}
\bibliography{papercites}

\begin{thebibliography}{10}

\bibitem{lu2022communicating}
H.~Lu and Y.~Zeng, ``Communicating with extremely large-scale array/surface: Unified modeling and performance analysis,'' {\em IEEE Transactions on Wireless Communications}, vol.~21, no.~6, pp.~4039--4053, 2022.

\bibitem{bjornson2020power}
E.~Bj{\"o}rnson and L.~Sanguinetti, ``Power scaling laws and near-field behaviors of massive {MIMO} and intelligent reflecting surfaces,'' {\em IEEE Open Journal of the Communications Society}, vol.~1, pp.~1306--1324, 2020.

\bibitem{liu2023near}
Y.~Liu, Z.~Wang, J.~Xu, C.~Ouyang, X.~Mu, and R.~Schober, ``Near-field communications: A tutorial review,'' {\em IEEE Open Journal of the Communications Society}, vol.~4, pp.~1999--2049, 2023.

\bibitem{bjornson2021primer}
E.~Bj{\"o}rnson, {\"O}.~T. Demir, and L.~Sanguinetti, ``A primer on near-field beamforming for arrays and reconfigurable intelligent surfaces,'' in {\em 55th Asilomar Conference on Signals, Systems, and Computers}, pp.~105--112, IEEE, 2021.

\bibitem{kosasih2024finite}
A.~Kosasih and E.~Bj{\"o}rnson, ``Finite beam depth analysis for large arrays,'' {\em IEEE Transactions on Wireless Communications}, vol.~23, no.~8, pp.~10015--10029, 2024.

\bibitem{wang2025analytical}
Z.~Wang, J.~Zhang, W.~Yi, H.~Xiao, H.~Du, D.~Niyato, B.~Ai, and D.~W.~K. Ng, ``Analytical framework for effective degrees of freedom in near-field {XL-MIMO},'' {\em IEEE Transactions on Wireless Communications}, vol.~24, no.~4, pp.~3465--3482, 2025.

\bibitem{chen2024non}
Y.~Chen and L.~Dai, ``Non-stationary channel estimation for extremely large-scale {MIMO},'' {\em IEEE Transactions on Wireless Communications}, vol.~23, no.~7, pp.~7683--7697, 2024.

\bibitem{xu2024joint}
W.~Xu, A.~Liu, M.-j. Zhao, and G.~Caire, ``Joint visibility region detection and channel estimation for {XL-MIMO} systems via alternating {MAP},'' {\em IEEE Transactions on Signal Processing}, vol.~72, pp.~4827--4842, 2024.

\bibitem{lu2023near}
Y.~Lu and L.~Dai, ``Near-field channel estimation in mixed {LoS/NLoS} environments for extremely large-scale {MIMO} systems,'' {\em IEEE Transactions on Communications}, vol.~71, no.~6, pp.~3694--3707, 2023.

\bibitem{lu2024tutorial}
H.~Lu, Y.~Zeng, C.~You, Y.~Han, J.~Zhang, Z.~Wang, Z.~Dong, S.~Jin, C.-X. Wang, T.~Jiang, {\em et~al.}, ``A tutorial on near-field {XL-MIMO} communications toward {6G},'' {\em IEEE Communications Surveys \& Tutorials}, vol.~26, no.~4, pp.~2213--2257, 2024.

\bibitem{dong2022near}
Z.~Dong and Y.~Zeng, ``Near-field spatial correlation for extremely large-scale array communications,'' {\em IEEE Communications Letters}, vol.~26, no.~7, pp.~1534--1538, 2022.

\bibitem{tian2025mid}
J.~Tian, Y.~Han, X.~Li, S.~Jin, and C.-K. Wen, ``Mid-band extra large-scale {MIMO} system: Channel modeling and performance analysis,'' {\em IEEE Transactions on Communications}, vol.~73, no.~2, pp.~1025--1041, 2025.

\bibitem{demir2024spatial}
{\"O}.~T. Demir, A.~Kosasih, and E.~Bj{\"o}rnson, ``Spatial correlation modeling and {RS-LS} estimation of near-field channels with uniform planar arrays,'' in {\em IEEE 25th International Workshop on Signal Processing Advances in Wireless Communications (SPAWC)}, pp.~236--240, 2024.

\bibitem{stutzman2012antenna}
W.~L. Stutzman and G.~A. Thiele, {\em Antenna theory and design}.
\newblock John Wiley \& Sons, 2013.

\bibitem{selvan2017fraunhofer}
K.~T. Selvan and R.~Janaswamy, ``Fraunhofer and fresnel distances: Unified derivation for aperture antennas,'' {\em IEEE antennas and propagation magazine}, vol.~59, no.~4, pp.~12--15, 2017.

\bibitem{yuan2023spatial}
Z.~Yuan, J.~Zhang, Y.~Ji, G.~F. Pedersen, and W.~Fan, ``Spatial non-stationary near-field channel modeling and validation for massive {MIMO} systems,'' {\em IEEE Transactions on Antennas and Propagation}, vol.~71, no.~1, pp.~921--933, 2023.

\bibitem{3gpp38901}
{3GPP}, ``Study on channel model for frequencies from 0.5 to 100 {GHz},'' Technical Report TR 38.901, Release 19, July 2026.

\end{thebibliography}

\end{document}